\documentclass[lettersize,journal]{IEEEtran}
\usepackage{amsmath,amsfonts}
\usepackage{algorithmic}
\usepackage{algorithm}
\usepackage{array}
\usepackage[caption=false,font=normalsize,labelfont=sf,textfont=sf]{subfig}
\usepackage{textcomp}
\usepackage{stfloats}
\usepackage{url}
\usepackage{verbatim}
\usepackage{graphicx}
\usepackage{cite}
\usepackage{hyperref}
\usepackage{amsmath}
\usepackage{multirow}
\usepackage{booktabs}
\usepackage{amssymb}
\usepackage{color}
\usepackage{orcidlink}
\usepackage{threeparttable}
\begin{document}

\title{ChainSep: Iterative Sound Separation by Leveraging Aggregated Acoustic Information}

\author{Tianhao Wang\textsuperscript{\orcidlink{0009-0004-9915-1235}}, 
Xiaoxue Luo\textsuperscript{\orcidlink{0009-0006-4802-0539}}, 
Lantian Li\textsuperscript{\orcidlink{0000-0002-5546-8060}}, 
Dong Wang\textsuperscript{\orcidlink{0000-0002-1286-0644}}, \IEEEmembership{Senior Member, IEEE}      % <-this % stops a space
\thanks{This work was supported by the National Natural Science Foundation of China (NSFC) under Grants 62301075 and 62171250. Tianhao Wang and Xiaoxue Luo contributed equally to this work. Lantian Li and Dong Wang are the corresponding authors.}% <-this % stops a space
\thanks{T. Wang, X. Luo, and L. Li are with the School of Artificial Intelligence, Beijing University of Posts and Telecommunications, Beijing 100876, China (E-mail: \{wangth,luoxx,lilt\}@bupt.edu.cn).
D. Wang is with BNRist at Tsinghua University, Beijing 100084, China (E-mail: wangdong99@mails.tsinghua.edu.cn).}
}

% The paper headers
%\markboth{Journal of \LaTeX\ Class Files,~Vol.~14, No.~8, August~2021}%
%{Shell \MakeLowercase{\textit{et al.}}: A Sample Article Using IEEEtran.cls for IEEE Journals}

% \IEEEpubid{0000--0000/00\$00.00~\copyright~2021 IEEE}
% Remember, if you use this you must call \IEEEpubidadjcol in the second
% column for its text to clear the IEEEpubid mark.

\maketitle

\begin{abstract}
Text-queried universal sound separation has recently emerged as a flexible way to isolate target sound events from complex mixtures. In this paper, we evaluate ChainSep under a label-derived text-query setting, where event names from AudioSet and VGGSound are encoded by a text encoder and used as target queries. Existing query-based methods typically recover each event independently, overlooking the acoustic context that previously separated events may provide for later separation. Inspired by the human auditory system's tendency to parse sound in an ``easy-to-hard'' manner, we propose ChainSep, an iterative separation approach that first identifies an \textbf{easy-to-hard order} for the events using an audio event detection (AED) model, and then recovers the events sequentially. At each iteration, previously recovered events are aggregated into an audio-pool representation, which is used as contextual information to recover the next event. Extensive experiments on the AudioSet and VGGSound datasets demonstrate that ChainSep consistently outperforms strong baselines for 2$\sim$5 source mixtures. Moreover, ChainSep supports a query-free setting in which the events in the mixture are unknown. Further analysis confirms that the improvement is attributed to (1) the iterative separation process that follows the ``easy-to-hard'' principle, and (2) conditioning on aggregated acoustic contextual information. Source code and audio samples can be found at \url{https://github.com/asip-cslt/chainsep}.
\end{abstract}

\begin{IEEEkeywords}
Universal sound separation, target sound extraction, chained iterative separation
\end{IEEEkeywords}

\section{Introduction}

\IEEEPARstart{I}{n} real-world environments, an audio signal is often a mixture of multiple audio events, such as human speech, music, pet vocalizations, and various types of ambient noise. Separating individual events from mixed signals is a central problem for downstream applications, such as environmental sensation, human-computer interaction, and assistive listening \cite{wang2018supervised}. 

\subsection{Universal Sound Separation}

Early sound separation research was largely developed in domain-specific tasks and closed-set settings, where the types of audio events are fixed and known as a prior. For example, Conv-TasNet \cite{luo2019conv}, DPRNN \cite{luo2020dual}, and SepFormer \cite{subakan2021attention} decompose a mixture into multiple speech signals, and music separation models separate a mixed music signal into a small predefined set of music instruments \cite{cano2018musical}. While effective in their target domains, these models are inherently limited in class coverage and lack generalization to open-ended acoustic scenes.

To address this problem, query-based universal sound separation models target a broader range of sound events \cite{kavalerov2019universal}, \cite{wisdom2020unsupervised}, \cite{kong2023universal}. In this paradigm, users provide a ``query'' to specify which event to recover, and the model uses the query as additional context to recover the target event. Queries can take various forms, including images \cite{zhao2018sound}, \cite{chen2023iquery}, \cite{dong2023clipsep}, audio clips \cite{gfeller2021one}, \cite{delcroix2022soundbeam}, \cite{kilgour22_interspeech}, \cite{chen2022zero}, class labels \cite{delcroix2022soundbeam}, \cite{ochiai20_interspeech}, \cite{veluri2023real}, or text descriptions \cite{kilgour22_interspeech}, \cite{liu22w_interspeech}.

Among all these query forms, the text-based query is particularly attractive due to its ease of use and flexibility. In the broad LASS setting, text queries can be free-form natural-language descriptions, which is useful for applications such as video editing and interactive content creation. The present work focuses on a more controlled label-derived text-query setting: AudioSet/VGGSound event names, such as ``guitar'' or ``dog barking'', are encoded as textual queries. This setting is less general than unrestricted free-form language querying, but it is a common and practical protocol for universal and target sound separation.

Several key improvements have been made in this direction. Advances in large-scale pretrained audio-text models \cite{devlin2019bert}, \cite{raffel2020exploring}, \cite{radford2021learning}, \cite{elizalde2023clap} have greatly improved text-based querying, where text is used to specify target events \cite{liu2024separate}, \cite{ma2024clapsep}. Wang et al. revisited the design of query embeddings for universal sound separation and proposed an embedding approach that better serves the separation objective \cite{wang2024consistent}. Nguyen et al. proposed a collision-less and balanced sampling approach to generate mixed signals for model training \cite{nguyen2025collision}. Yin et al. proposed a hierarchical modeling framework with an explicit semantic alignment stage, making the overall separation pipeline more structured and stable \cite{yin2025text}. Saijo et al. investigated how to leverage audio-only data to provide additional supervision \cite{saijo2025leveraging}, while Ma et al. studied a new training scheme without using audio-text paired data \cite{ma2025language}. Finally, Ma et al. proposed using both text and reference audio to enhance representations of target events \cite{ma2024clapsep}.

All the methods mentioned above can be regarded as \emph{discriminative methods}, where the models produce and employ a \emph{mask matrix} to select the target event. Recently, generative methods have also been applied to sound separation. Hai et al. propose DPM-TSE \cite{hai2024dpm}, casting target extraction as diffusion-based conditional generation. Yuan et al. propose FlowSep \cite{yuan2025flowsep}, using rectified flow matching as an alternative generative training framework. Wang et al. propose SoloAudio \cite{wang2025soloaudio}, using a language-oriented audio diffusion transformer. Feng et al. propose Hybrid-Sep \cite{feng2025hybrid}, combining pretrained model fusion with adversarial diffusion training. Some initial efforts further incorporate large language models to support more automated open-world separation or to scale universal separation using them. Mahmud et al. propose OpenSep \cite{mahmud2024opensep}, leveraging large language models with textual inversion for open-world sound separation, while Wang et al. propose UniSep \cite{wang2025unisep}, aiming at universal target sound separation with language models at scale.

\subsection{Proposal for Iterative Sound Separation}

Most existing text-queried methods follow an independent-query paradigm, where each event is recovered independently. More specifically, when recovering a particular event, the previously recovered events are simply ignored. This is not intuitively rational: for humans, the already-known events contribute to our understanding of an unknown event. 

Inspired by the human auditory system’s tendency to parse audio in an ``easy-to-hard'' manner with progressively refined attention \cite{bregman1994auditory}, \cite{o2019hierarchical}, we propose ChainSep, a chained iterative label-derived text-queried sound separation framework. Instead of treating multi-event separation as a set of mutually independent queries, we model it as an iterative process that sequentially separates events within the mixture. Specifically, we first leverage an upstream audio event detection (AED) model (e.g., PANNs \cite{kong2020panns}, AST \cite{gong21b_interspeech}, or CED \cite{dinkel2024ced}) to score candidate events and determine an easy-to-hard separation order. Then, at each iteration, the model conditions not only on the mixture and the current event’s text queries, but also on an acoustic representation that aggregates representations of previously separated events, thus providing audio context for the next separation step.

The main contributions of this paper are summarized as follows:

(1) We propose ChainSep, an iterative framework for label-derived text-queried sound separation, which models the dependency among audio events in a way that humans perceive mixed signals. 

(2) We conduct extensive experiments on AudioSet \cite{gemmeke2017audio} and VGGSound \cite{chen2020vggsound}, demonstrating the effectiveness and practical potential of ChainSep. 

(3) We employ ChainSep in a more realistic yet more challenging query-free scenario, where the audio events in a mixed signal are not known in prior. Results demonstrate that if the number of events can be well estimated, ChainSep can largely hold its performance.

\begin{figure*}
\centerline{\includegraphics[width=1.8\columnwidth]{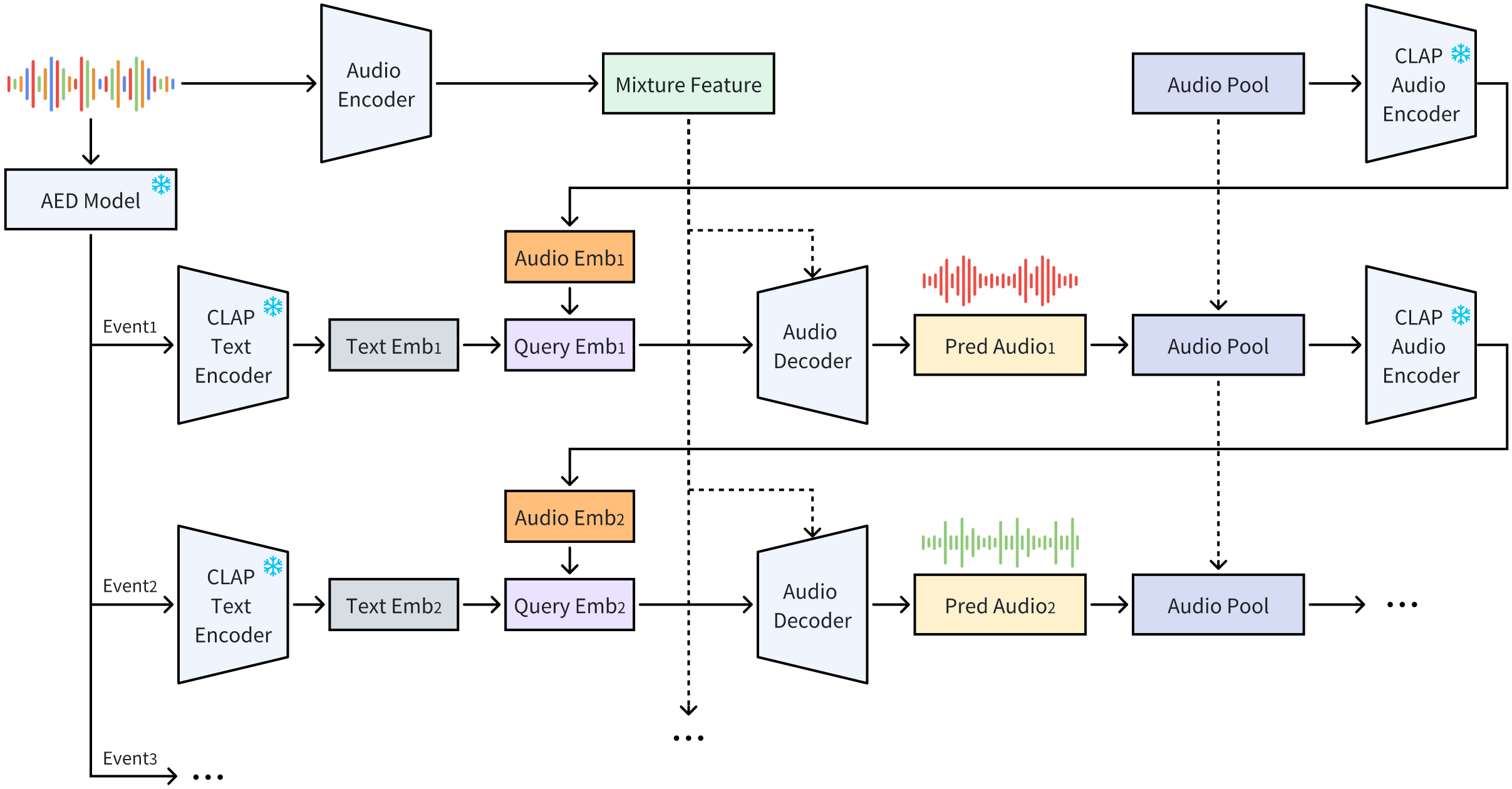}}
\caption{Overview of the proposed ChainSep framework. A pretrained AED model first estimates the salience of the queried events and determines an easy-to-hard separation order. The separator then performs iterative target sound separation following this order. At each iteration, the current target text embedding is fused with an audio-pool embedding derived from all previously separated sources, providing aggregated acoustic context for subsequent separation.}
\label{fig:framework}
\end{figure*}

\section{Related Work}

Our research is related to both text-queried separation and label-conditioned target sound extraction. In the broad LASS setting, a separator is expected to accept free-form natural-language descriptions. LASS-Net \cite{liu22w_interspeech} is among the early works that demonstrated text-queried separation in open-world acoustic scenes, enabling queries beyond a fixed set of labels. However, the number of event types was limited, and the model performance was weak.

More recent models leverage large-scale pre-trained models to obtain semantically aligned audio and text representations, which provide a stronger conditioning signal for downstream separation. AudioSep \cite{liu2024separate} follows this direction and substantially strengthens text-queried separation on datasets AudioSet and VGGSound, by building the separator on top of pretrained audio-text representations. CLAPSep \cite{ma2024clapsep} introduces an additional non-target text condition that summarizes the other events in the mixture, providing an explicit ``what-not-to-extract'' signal for suppressing interference in multi-event mixtures.

Different from free-form LASS, another line of work conditions separation on class labels, task identifiers, or enrolled target categories. This setting is closely related to class-label-guided universal sound separation and target sound extraction (TSE), where the user specifies the desired sound category and the separator extracts sources belonging to that category. SoundBeam \cite{delcroix2022soundbeam} supports class-label and reference-audio conditioning for target sound extraction, and related target sound selection/extraction studies further demonstrate the practicality of user-specified target categories \cite{ochiai20_interspeech,veluri2023real}. Recent task-aware unified separation \cite{saijo2025taskaware} and weakly labelled universal source separation \cite{kong2025weaklylabelled} studies similarly show that label- or task-level semantic conditions are an important and practical interface for universal separation. Our experimental protocol follows this label-derived text setting: AudioSet/VGGSound event names are encoded by a text encoder and used as positive or negative query conditions. Therefore, the current experiments should be interpreted as evaluating ChainSep under label-derived textual queries rather than as a full demonstration of unrestricted free-form language querying.

Beyond text-only querying, multimodal querying has been explored to make the target specification more precise \cite{li2023target,ma2024clapsep}. For example, OmniSep \cite{cheng2025omnisep} supports specifying the target through omni-modal queries and builds this capability by adopting a parameter-frozen ImageBind \cite{girdhar2023imagebind} model as a unified query encoder. While such approaches can be advantageous when the target is hard to specify with text alone, they typically require externally collected reference audio for audio-conditioned separation, which increases deployment cost, and the reference audios may be significantly different from the source signals in the mixture.

Our ChainSep is constructed based on CLAPSep \cite{ma2024clapsep}, but introduces an iterative inference process following the ``easy-to-hard'' principle of human auditory systems. This allows for more effective information usage, leading to improved performance.

\section{Method}

\subsection{Overall Framework}

The overall framework of ChainSep is illustrated in Figure~\ref{fig:framework}. 
The workflow can be summarized as follows. First, the system uses a pre-trained AED model to estimate the salience of sound events in the mixture and, accordingly, determines an easy-to-hard order for the target events in the query set. Next, the events are separated in the determined easy-to-hard order iteratively. 
At each iteration, an audio pool module aggregates the audio signals separated in the previous iteration, and the produced audio embedding is combined with the text embedding of the target event of the current step.

\subsection{Problem Formulation}
A mixture waveform containing $N$ independent sources $s_1,s_2,...s_{N}$ can be expressed as $M=\sum_{i=1}^{N}s_i$. In our experiments, each $s_i$ corresponds to one labelled sound event, and event names are used as label-derived textual queries. Background noise is not modeled as a separate residual term; if an event class represents noise or ambience, it is treated as one of the sources in the same formulation. Otherwise, unlabelled background components are considered part of the mixture interference. Our goal is to recover all $N$ sources from the mixture $M$, yielding the set of estimated sources $\{\hat{s}_1,\hat{s}_2 ..., \hat{s}_{N}\}$.

\textbf{Vanilla separation paradigm:}  Text query-based methods typically decompose this task into $N$ independent subtasks. For early models such as AudioSep, LASS-Net, the separation for $s_i$ can be formally written as:

\[
\hat{s}_i=\mathcal{F}(M, c_i; \theta),
\]

\noindent where $\mathcal{F}$ denotes the separation network with parameters $\theta$, and $c_i$ is the query condition that describes the target source $s_i$, usually the text embedding of the target event like ``Guitar''. Clearly, the separation of any two target events is independent.

\textbf{Advanced separation paradigm: } More advanced separation models, such as CLAPSep, introduce a non-target condition $n_i$ that involves the text embeddings of all the non-target events, such as ``speech'' and ``laugh''. With this involved, the separation for $s_i$ can be formally written as:

\[
\hat{s}_i=\mathcal{F}(M, c_i, n_i; \theta),
\]

Including the non-target condition allows the model to know ``what event should not be extracted'', thereby improving separation. In this ``semantic sense'', the separation of two events is not independent. However, separation of $\hat{s}_i$ does not refer to any $\hat{s}_j$ for $j<i$, which means the separation for any two steps is independent in the ``acoustic sense''.

\textbf{Chained iterative separation paradigm:} We hypothesize that acoustic dependence is also important for audio separation. For instance, when humans listen to a song, if they are familiar with the background music, it is relatively easier to recognize the singer's words. 
This holds even we have been told all the music instruments, just like we know the non-target conditions $n_i$.

Motivated by this intuition, we design ChainSep, a chained iterative separation approach.
The new approach organizes the $N$ separation steps into an ordered chain-mode process. At the $i$-th iteration, the estimation of $\hat{s}_i$ depends not only on the mixture $M$ and the query condition $c_i$ and $n_i$, but also on the set of signals separated in all previous steps, denoted as $\mathcal{P}_{i-1}=\{\hat{s}_1, ..., \hat{s}_{i-1}\}$. We formalize this process as:

\[
\hat{s}_i=\mathcal{F}(M, c_i, n_i, p_i; \theta),
\]

\noindent where $c_i$ and $n_i$ are the same as before. The audio pool condition $p_i$ is derived from $\mathcal{P}_{i-1}$ to inform the model what has already been separated. This formulation fundamentally shifts the separation task from ``solving parallelly and independently'' to ``solving progressively'', enabling exploitation of acoustic contextual information.

\subsection{Implementation of ChainSep}
This section details the main components and workflow of ChainSep, and explains how it effectively exploits contextual acoustic information through iteration.

\subsubsection{Easy-to-hard order}

% Although the ChainSep formulation does not specify the separation order for the $N$ target events, we hypothesize that the order matters. Motivated by human perception experience, we propose an easy-to-hard principle. That is, we first separate the events that are easiest to separate, and then the harder ones. To achieve this, we use a pretrained AED model and score the ``ease'' of each target event using the confidence score output from the AED model. The underlying assumption is that a higher confidence score indicates a higher probability that the event exists, and thus is more salient and easier to detect. We emphasize that AED confidence is only a proxy for separation difficulty, since neural confidence scores can be miscalibrated \cite{guo2017calibration}. Easy-to-detect events are not always easy to separate, especially when events have similar salience, strong temporal overlap, or similar spectral patterns.
% This ``easy-to-hard'' principle mirrors human auditory perception, which prioritizes the most prominent sounds in a scene.

Although the ChainSep formulation does not specify the separation order for the N target events, we hypothesize that the order matters. Motivated by human perception experience, we propose an easy-to-hard principle. That is, firstly separate the events that are easiest to separate, and then the harder ones. To achieve this, we use a pretrained AED model and score the ``ease'' of each target event using the confidence score output from the AED model. The underlying assumption is that a higher confidence score indicates a higher probability that the event exists, and thus is more salient and easier to detect. 
This ``easy-to-hard'' principle mirrors human auditory perception, which prioritizes the most prominent sounds in a scene.

\subsubsection{Audio encoder}

To support comparative studies, we adopt a backbone that is largely consistent with CLAPSep, a mainstream audio separation model.
The pretrained CLAP audio encoder is used to encode the mixed audio \cite{elizalde2023clap}. It converts the mixture waveform $M$ into hierarchical deep audio features. This encoder is trainable during model training. 
% $\{H_e^l\}_{l=1}^L$

\subsubsection{Text Encoder}

The condition for the target event, denoted by $c_i$, is represented as a ``positive text embedding''. We extract it using the pretrained (fixed) CLAP text encoder. It explicitly specifies the target source to be separated at the current step.

The condition for the non-target events, denoted by $n_i$, is represented as a ``negative text embedding''. This embedding is also produced by the CLAP text encoder. More precisely, the text of each non-target event is embedded by the same fixed CLAP as $c_i$, and $n_i$ is derived as the average of all the non-target embeddings. In this work, these textual inputs are event labels rather than free-form descriptions.

\subsubsection{Audio pool}

ChainSep links previously independent separation tasks into a chained iterative process. At the $i$-th iteration, the model separates the target source $\hat{s}_i$ from the original mixture $M$ according to the current query condition. After separation, the newly estimated waveform $\hat{s}_i$ is added to the accumulated waveform in the audio pool, denoted as $\mathcal{A}$:

$$\mathcal{A}_i=\mathcal{A}_{i-1}+\hat{s}_i$$

\noindent where $\mathcal{A}_0$ is silence. Before the next iteration starts, the updated accumulated waveform $\mathcal{A}_i$ is fed into the audio encoder to produce a new audio-pool embedding $p_i$. This enables effective propagation of acoustic contextual information across iterations.
In this work, the audio encoder is implemented as a fixed CLAP encoder \cite{elizalde2023clap}.

Formally, let the positive text embedding, negative text embedding, and audio-pool embedding at the $i$-th iteration be $\mathbf{c}_i$, $\mathbf{n}_i$, and $\mathbf{p}_i \in \mathbb{R}^{D}$, respectively. We concatenate them to form the overall query condition $\mathbf{q}_i$:
\[
\mathbf{q}_i=[\mathbf{c}_i;\mathbf{n}_i;\mathbf{p}_i]\in\mathbb{R}^{3D}.
\]
\noindent which is then fed to the decoder as the conditioning vector.

\subsubsection{Decoder}

The decoder follows a symmetric hierarchical token semantic audio transformer (HTS-AT) \cite{chen2022hts} architecture. It fuses the query condition with the encoder features via feature-wise linear modulation (FiLM) \cite{perez2018film} and produces a target-source representation $H_d$.
We use a MaskNet consisting of several Transformer layers followed by a fully connected layer. MaskNet takes $H_d$ and the mixture magnitude spectrum $|M|$ as input and predicts a soft mask for the target source. Finally, we combine this mask with the mixture phase and reconstruct the time-domain waveform $\hat{s}$ using the inverse short-time Fourier transform (ISTFT).
To preserve the strong generalization of the pretrained CLAP model while adapting to downstream separation, we freeze the main parameters of the audio encoder during training and fine-tune it only via LoRA \cite{hu2022lora}.

%Formally, let each embedding have dimension $D$, i.e., $c_{pos},c_{neg},c_{pool}\in\mathbb{R}^D$. The overall query condition $c$ is the concatenation of the three: $c=[c_{pos};c_{neg};c_{pool}]\in\mathbb{R}^{3D}$.

\subsection{Model training}
ChainSep is trained end-to-end. We optimize the model using a linear combination of the signal-to-distortion ratio (SDR) and the scale-invariant signal-to-distortion ratio (SI-SDR) \cite{le2019sdr}. For a single separation step, the loss $\mathcal{L}$ is defined as
$$\mathcal{L}(\hat{s}, s) = -\lambda \cdot \text{SDR}(\hat{s}, s) - (1-\lambda) \cdot \text{SI-SDR}(\hat{s}, s),$$
where $\hat{s}$ and $s$ denote the predicted waveform and the ground-truth waveform, respectively. $\lambda$ is a hyperparameter that balances the two terms. Following prior work, we set it to 0.9. Using SDR as the dominant term helps the model recover the original energy scale of the target source, while SI-SDR further encourages waveform fidelity and perceptual quality. The definitions of SDR and SI-SDR are
$$\text{SDR}(\hat{s}, s) = 10 \log_{10} \frac{\|s\|^2}{\|s - \hat{s}\|^2},$$
$$\text{SI-SDR}(\hat{s}, s) = 10 \log_{10} \frac{\|\alpha s\|^2}{\|\alpha s - \hat{s}\|^2} \quad \text{where} \quad \alpha = \frac{\hat{s}^T s}{\|s\|^2}.$$

Since our framework is chained, a complete separation run with $N$ events produces a sequence of $N$ losses. The total training loss is the sum over all iterations:
$$\mathcal{L}_{\text{total}} = \sum_{i=1}^{N} \mathcal{L}(\hat{s}_i, s_i).$$

%Positive and negative text queries may not always be provided. To make the model flexible under different query compositions, we use three query settings during training: positive-only, negative-only\footnote{For instance, three events A+B+C in the mixture and we want to decode A, we can set positive='' and negative=B+C.}, and positive+negative. We sample these settings with probabilities 0.25, 0.25, and 0.5, respectively. When a positive or negative text query is missing, its corresponding embedding is set to the zero vector $\mathbf{0}\in\mathbb{R}^D$.

\section{Experiments}
\subsection{Experimental Setup}
\subsubsection{Datasets}
We conduct experiments on AudioSet and VGGSound. We first use the label-quality annotations provided by AudioSet\footnote{\url{https://research.google.com/audioset/dataset/index.html}} to select event labels with a quality score of at least 80\% and with corresponding classes in VGGSound. This yields 96 event labels. The training set consists of the AudioSet single-label training split and 104,597 VGGSound training clips across these 96 classes.
For evaluation, we use 654 samples from the AudioSet single-label test split that fall into the 96 classes, and 4,176 samples from the official VGGSound AS-Test\footnote{\url{https://github.com/hche11/VGGSound/blob/master/data/AStest.csv}} split within the same label set. We then construct 2-, 3-, 4-, and 5-source mixtures from these samples. When generating each mixture, we uniformly sample the inter-source SNR from [-3, 3] dB. For each source count $N$, we create 1,000 mixtures for AudioSet and 2,000 mixtures for VGGSound for evaluation.

Unless otherwise specified, all experiments use event labels as the query content. Specifically, for a target class $y_i$, we use its textual class name as the positive query and encode it with the CLAP text encoder. Negative queries are built from the class names of the remaining events in the same mixture. Therefore, our evaluation should be interpreted as label-derived text-conditioned separation, not as a full free-form LASS benchmark with arbitrary long natural-language descriptions.

\subsubsection{Implementation Details}
Our ChainSep model is built on top of the public CLAP checkpoint\footnote{\url{https://huggingface.co/lukewys/laion_clap/blob/main/music_audioset_epoch_15_esc_90.14.pt}} trained on a combination of music, AudioSet, and LAION-Audio-630K \cite{wu2023large}. We use CLAP to keep the representation backbone comparable with CLAPSep and isolate the effect of chained inference. The input audio is 10s clips sampled at 32 kHz. For the separation decoder, we compute a linear spectrogram with a 1024-point window and a hop size of 320 samples, yielding 513 frequency bins and 1001 time frames. In parallel, we follow the CLAP audio front end to extract a 64-bin Mel spectrogram. Specifically, we first up-sample the waveform to 48 kHz, then compute a 1024-point STFT with a hop of 480 samples, and finally project the resulting linear spectrogram onto a Mel-spectrogram.

For the audio event detector, we adopt the CED-Base audio tagging model \cite{dinkel2024ced}, which provides stable class-wise confidence scores for easy-to-hard scheduling. We initialize it from the publicly released checkpoint, replace its final classification layer with a new linear head over 96 classes consistent with our label set, and fine-tune it on our data.

The separation decoder follows the same architecture and hyper-parameter configuration as CLAPSep, and during training, only the separation decoder and LoRA adapters on the CLAP audio encoder are updated. We optimize the model using AdamW \cite{loshchilov2018decoupled} with a batch size of 32, and train it for 62K steps on 6 NVIDIA A6000 GPUs.

\subsubsection{Evaluation Metrics}
We evaluate performance using signal-to-distortion ratio improvement (SDRi) and scale-invariant signal-to-distortion ratio improvement (SI-SDRi) as our metrics. These metrics measure the improvement in SDR and SI-SDR when separating the output from the original mixture. They are defined as
$$\text{SDRi}(\hat{s}, M, s) = \text{SDR}(\hat{s}, s) - \text{SDR}(M, s),$$
$$\text{SI-SDRi}(\hat{s}, M, s) = \text{SI-SDR}(\hat{s}, s) - \text{SI-SDR}(M, s),$$
where $\hat{s}$, $M$, and $s$ denote the separated source, the original mixture, and the ground-truth reference source, respectively.

\subsection{Experiments with Known Events}

Our main experiments are based on typical settings of previous studies, that is, the audio events are known. This is not very realistic, as audio events are usually not predefined in practical applications. Nevertheless, we can compare ChainSep with previous studies under this setting.

\subsubsection{Two-source Mixtures}

We first compare it with mainstream text-queried separation models under a simple 2-source mixing setting. We evaluate the officially released checkpoints of these models (marked with * in the tables). For a fair comparison, we also retrain all models under the same experimental setup using the same training data, and test them on each evaluation set. The results are reported in Table~\ref{tab:2mix}.

\begin{table}[htb!]
\centering
\caption{Evaluation results on AudioSet and VGGSound test sets under the 2-source mixing setting.}
\label{tab:2mix}
% \resizebox{1.0\columnwidth}{!}{
\begin{tabular}{lcccc}
\toprule
\multirow{2}{*}{\textbf{Model}} & \multicolumn{2}{c}{\textbf{AudioSet-Single-Eval}} & \multicolumn{2}{c}{\textbf{VGGSound-AS-Test}} \\
            & SDRi      & SI-SDRi   & SDRi      & SI-SDRi   \\
\cmidrule(r){1-1} \cmidrule(r){2-3} \cmidrule(r){4-5}
LASS-Net*   & 2.835     & -2.119    & 2.177     & -3.793    \\
AudioSep*   & 7.968     & 6.479     & 7.130     & 5.010     \\
AudioSep    & 6.982     & 5.563     & 6.089     & 4.149     \\
CLAPSep*    & 8.720     & 7.853     & 6.898     & 5.902     \\
CLAPSep     & 9.734     & 8.919     & 8.607     & 7.760     \\
ChainSep    & \textbf{10.062}   & \textbf{9.240}    & \textbf{9.013}    & \textbf{8.190}    \\

\bottomrule
\end{tabular}
% }
\end{table}

As shown, ChainSep consistently achieves higher SDRi and SI-SDRi than all compared methods on both the AudioSet and VGGSound test sets. In particular, compared with CLAPSep, which also builds on CLAP, ChainSep delivers consistent gains in SI-SDRi under the same pretrained audio-text encoder. This suggests that introducing chained iterative separation and audio-pool conditioning substantially improves interference suppression and target extraction.

\subsubsection{Multi-source Mixtures}

Even in the relatively simple 2-source mixing setting, exploiting acoustic contextual information already yields tangible benefits. To better reflect real-world scenarios with heavy multi-event overlap, we further conduct a systematic evaluation under a unified setting with 2-, 3-, 4-, and 5-source mixtures. Specifically, all methods are trained with a single model on mixed training data spanning 2$\sim$5 source mixtures, and evaluated on 2$\sim$5mix test sets constructed from AudioSet and VGGSound. We use the corresponding ground-truth event labels as queries. The results are reported in Table~\ref{tab:2to5mix}.

\begin{table}[htb!]
\centering
\caption{Evaluation results on AudioSet and VGGSound test sets under 2$\sim$5 source mixing settings.}
\label{tab:2to5mix}
\begin{tabular}{llcccc}
\toprule
\multirow{2}{*}{\textbf{Model}} & \multirow{2}{*}{\textbf{Mix}} &
\multicolumn{2}{c}{\textbf{AudioSet-Single-Eval}} &
\multicolumn{2}{c}{\textbf{VGGSound-AS-Test}} \\
& & SDRi & SI-SDRi & SDRi & SI-SDRi \\
\cmidrule(r){1-1} \cmidrule(r){2-2} \cmidrule(r){3-4} \cmidrule(r){5-6}

\multirow{4}{*}{AudioSep}
& 2mix & 6.876 & 5.212 & 5.780 & 3.343 \\
& 3mix & 7.546 & 4.929 & 6.747 & 3.236 \\
& 4mix & 8.062 & 4.763 & \textbf{7.461} & 2.981 \\
& 5mix & \textbf{8.517} & 4.445 & \textbf{8.059} & 2.922 \\
\cmidrule(r){1-1} \cmidrule(r){2-2} \cmidrule(r){3-4} \cmidrule(r){5-6}

\multirow{4}{*}{CLAPSep}
& 2mix & 9.773 & 8.796 & 8.619 & 7.552 \\
& 3mix & 8.579 & 7.429 & 7.178 & 5.909 \\
& 4mix & 7.812 & 6.673 & 6.207 & 4.986 \\
& 5mix & 7.105 & 6.014 & 5.680 & 4.509 \\
\cmidrule(r){1-1} \cmidrule(r){2-2} \cmidrule(r){3-4} \cmidrule(r){5-6}

\multirow{4}{*}{ChainSep}
& 2mix & \textbf{10.320} & \textbf{9.359} & \textbf{9.187} & \textbf{8.137} \\
& 3mix & \textbf{9.282} & \textbf{8.086} & \textbf{7.895} & \textbf{6.588} \\
& 4mix & \textbf{8.693} & \textbf{7.475} & 6.922 & \textbf{5.615} \\
& 5mix & 8.073 & \textbf{6.873} & 6.399 & \textbf{5.129} \\
\bottomrule
\end{tabular}
\end{table}

Overall, as the number of sources in the test mixtures increases from 2 to 5, the performance of all methods declines as the task becomes more challenging. This trend is expected. However, across both datasets and all mixture levels, ChainSep consistently achieves the best and most stable SI-SDRi performance. Its degradation from 2mix to 5mix is also noticeably more gradual than that of CLAPSep. This indicates that when more events co-occur, the existing independent-query paradigm is more prone to breaking down under heavy overlap, whereas our context-aware chained separation framework remains robust in highly mixed conditions.

Notably, in a few heavily overlapped settings, AudioSep attains higher SDRi than ChainSep, but its SI-SDRi is substantially lower. This can be understood by considering the training objective. AudioSep uses an $L_1$ waveform loss, which tends to match the energy envelope and imposes a weaker constraint on waveform-direction alignment between the prediction and the reference. In contrast, ChainSep is trained with a combined SDR and SI-SDR loss, which directly constrains the energy ratio between the target projection and the orthogonal residual. It therefore penalizes residual interference that is not aligned with the target waveform more strongly. As a result, under complex multi-event mixtures, ChainSep may slightly sacrifice SDRi in a few cases, but yields markedly higher SI-SDRi and perceptually cleaner outputs.

Together with the audio-pool aggregation of previously separated sources and the AED-guided easy-to-hard schedule, ChainSep can use earlier ``easy'' events as acoustic priors for subsequent ``hard'' events. It effectively constructs scene-aware audio cues from within the mixture itself. This becomes increasingly beneficial as the number of sources grows and the acoustic scene becomes more complex.

\subsubsection{
Statistical Stability Analysis}

\begin{table}[htb!]
\centering
\caption{Paired bootstrap confidence intervals of ChainSep improvements over the CLAPSep on a per-mixture basis. $\Delta$ denotes ChainSep minus the CLAPSep.}
\label{tab:paired_bootstrap_ci}
\begin{tabular}{llcc}
\toprule
Dataset & Mix & $\Delta$ SDRi (95\% CI) & $\Delta$ SI-SDRi (95\% CI) \\
\midrule
\multirow{4}{*}{AudioSet}
& 2mix & 0.547 [0.459, 0.637] & 0.564 [0.461, 0.668] \\
& 3mix & 0.688 [0.566, 0.809] & 0.640 [0.508, 0.770] \\
& 4mix & 0.882 [0.787, 0.977] & 0.803 [0.703, 0.907] \\
& 5mix & 0.968 [0.885, 1.052] & 0.860 [0.774, 0.944] \\
\midrule
\multirow{4}{*}{VGGSound}
& 2mix & 0.569 [0.489, 0.650] & 0.587 [0.500, 0.674] \\
& 3mix & 0.719 [0.647, 0.792] & 0.680 [0.603, 0.758] \\
& 4mix & 0.710 [0.639, 0.782] & 0.628 [0.552, 0.704] \\
& 5mix & 0.722 [0.664, 0.780] & 0.623 [0.561, 0.684] \\
\bottomrule
\end{tabular}
\end{table}

To further examine whether the observed improvements are stable, we conduct a paired bootstrap analysis on a per-mixture basis. Specifically, we use CLAPSep as the baseline and compute the paired difference between ChainSep and CLAPSep for each test mixture. For an $N$-source mixture, the source-wise SDRi and SI-SDRi values are first averaged to obtain mixture-level scores. We then resample the paired mixture-level differences with replacement and compute the mean improvement for each resampled set. This process is repeated 10,000 times, and the 2.5th and 97.5th percentiles are used as the 95\% confidence interval. For each mixture level, the analysis is performed on 1,000 AudioSet mixtures and 2,000 VGGSound mixtures.

{Table~\ref{tab:paired_bootstrap_ci} reports the mean improvements and their paired bootstrap 95\% confidence intervals. All confidence intervals are strictly above zero for both SDRi and SI-SDRi across the two datasets and all 2$\sim$5mix settings. This indicates that the gains of ChainSep over CLAPSep are stable at the per-mixture level, rather than being caused by a small number of outlier samples. In addition, the positive intervals are observed not only under heavily overlapped mixtures, but also under the relatively simple 2mix condition, further supporting the consistency of the proposed chained separation framework.

\subsection{Ablation Studies}

\begin{table*}[htb!]
\centering
\caption{Ablation study of the audio pool module in ChainSep, reporting SI-SDRi on the VGGSound-AS-Test set. We denote ``with audio pool'' and ``without audio pool'' as ``w/ AP'' and ``w/o AP'', respectively.}
\label{tab:ablation_audio_pool}
% \resizebox{1.0\columnwidth}{!}{
\begin{tabular}{lcccccccc}
\toprule
\multirow{2}{*}{\textbf{ChainSep Step}} &
\multicolumn{2}{c}{\textbf{2mix}} &
\multicolumn{2}{c}{\textbf{3mix}} &
\multicolumn{2}{c}{\textbf{4mix}} &
\multicolumn{2}{c}{\textbf{5mix}} \\
 & w/o AP & w/ AP & w/o AP & w/ AP & w/o AP & w/ AP & w/o AP & w/ AP \\
\cmidrule(r){1-1} \cmidrule(r){2-3} \cmidrule(r){4-5} \cmidrule(r){6-7} \cmidrule(r){8-9}
Overall & 8.069 & 8.137 & 6.479 & 6.588 & 5.492 & 5.615 & 5.030 & 5.129 \\
Step-1  & 8.023 & 8.023 & 7.263 & 7.263 & 6.946 & 6.946 & 7.003 & 7.003 \\
Step-2  & 8.115 & 8.251 & 6.551 & 6.570 & 6.058 & 6.080 & 6.021 & 5.984 \\
Step-3  & -     & -     & 5.622 & 5.931 & 5.032 & 5.232 & 4.894 & 4.948 \\
Step-4  & -     & -     & -     & -     & 3.932 & 4.201 & 3.956 & 4.091 \\
Step-5  & -     & -     & -     & -     & -     & -     & 3.277 & 3.618 \\
\bottomrule
\end{tabular}
% }
\end{table*}

\subsubsection{Effect of Audio Pool}

The audio pool is a core component of ChainSep. It explicitly propagates acoustic information from already separated sources across separation steps. In this section, we analyze its impact by comparing two settings: ``with audio pool'' and ``without audio pool''. When removing the audio pool, we set the audio embedding in the query condition to zero and keep only the text queries. All other network components and training configurations remain unchanged. We evaluate on the VGGSound-AS-Test set. The results are reported in Table~\ref{tab:ablation_audio_pool}. For brevity, we only report SI-SDRi in the table. SDRi shows the same trend.

Across 2-, 3-, 4-, and 5-source mixtures, ChainSep with the audio pool improves the overall SI-SDRi by 0.1 dB on average. The gain becomes larger as the number of sources increases. A step-wise breakdown of the chained process (Step-1 to Step-5) provides further insights. Once the audio pool becomes active (from Step-2), the ``w/ AP'' setting yields consistent positive gains at every step. The improvement is more pronounced in later steps. Under some heavily mixed conditions, the gains in the last few steps exceed 0.2-0.3 dB.

These results indicate that the audio pool is particularly important for the tail of the chain, where events are harder to separate. As the iteration proceeds, the model can continuously extract acoustic priors from earlier, relatively easy events and use them as cues for subsequent difficult events. This helps stabilize and improve separation quality under strong overlap.

In summary, while the overall improvement brought by the audio pool is numerically modest, it is stable and consistent, and it scales with scene complexity. More importantly, it substantially strengthens performance in the later stages of the chained process, allowing the easy-to-hard iterative parsing to take effect. This ablation provides strong evidence that the audio pool is a necessary bridge for acoustic contextual information and a key design choice that distinguishes ChainSep from conventional independent-query methods.

\subsubsection{Effect of Iterative Separation}

\begin{table*}[htb!]
\centering
\caption{Ablation study on chained iterative separation without audio pool on VGGSound-AS-Test.}
\label{tab:abl_text_chain}
% \resizebox{1.0\columnwidth}{!}{
\begin{tabular}{lcccccccc}
\toprule
\multirow{2}{*}{\textbf{Model}} &
\multicolumn{2}{c}{\textbf{VGGSound-AS-Test-2mix}} &
\multicolumn{2}{c}{\textbf{VGGSound-AS-Test-3mix}} &
\multicolumn{2}{c}{\textbf{VGGSound-AS-Test-4mix}} &
\multicolumn{2}{c}{\textbf{VGGSound-AS-Test-5mix}} \\
\cmidrule(lr){2-3}\cmidrule(lr){4-5}\cmidrule(lr){6-7}\cmidrule(lr){8-9}
& \textbf{SDRi} & \textbf{SI-SDRi}
& \textbf{SDRi} & \textbf{SI-SDRi}
& \textbf{SDRi} & \textbf{SI-SDRi}
& \textbf{SDRi} & \textbf{SI-SDRi} \\
\midrule
ChainSep-only-pos-text  & 7.254 & 5.492 & 6.437 & 4.975 & 5.686 & 4.446 & 5.162 & 4.085 \\
ChainSep-text-chain     & 7.932 & 6.307 & 6.934 & 5.538 & 6.024 & 4.832 & 5.459 & 4.403 \\
CLAPSep                 & 8.619 & 7.552 & 7.178 & 5.909 & 6.207 & 4.986 & 5.680 & 4.509 \\
ChainSep    & \textbf{9.187} & \textbf{8.137} & \textbf{7.895} & \textbf{6.588} & \textbf{6.922} & \textbf{5.615} & \textbf{6.399} & \textbf{5.129} \\
\bottomrule
\end{tabular}
% }
\end{table*}

To further isolate and quantify the contribution of the chained iterative separation process itself, we construct a text-only chained variant, \textit{ChainSep-text-chain}, by removing the audio pool. At iteration $i$, we use the current target label $y_i$ as the positive text query. We build the negative text query by progressively accumulating the labels of previously separated events, $\{y_1, y_2, ..., y_{i-1}\}$. When multiple negative labels are present, we average their text embeddings. We further compare this variant with \textit{ChainSep-only-pos-text}, which uses only the positive text query without chained propagation, as well as CLAPSep, where each separation step uses all negative labels. The results are reported in Table~\ref{tab:abl_text_chain}.

Under the VGGSound-AS-Test 2$\sim$5mix setting, \textit{text-chain} improves over \textit{only-pos-text} by about 0.3-0.7 dB in SDRi and 0.3-0.8 dB in SI-SDRi. This indicates that, even without audio-modal contextual cues, the chained iterative process can still suppress interfering events in a stable manner by progressively accumulating negative semantic constraints. The consistent gains validate the standalone effectiveness of the chained iteration mechanism under text-only conditioning.

We further compare \textit{text-chain} with CLAPSep. Although \textit{text-chain} uses only about half as many negative text labels as CLAPSep overall, the gap between the two methods shrinks markedly as the mixture becomes more crowded. For an n-source mixture, the number of negative labels in \textit{text-chain} increases from $0$ to $n$--$1$ across iterations. In contrast, CLAPSep uses $n$--$1$ negative labels for every separation step. Using SI-SDRi as an example, \textit{text-chain} trails CLAPSep by about 1.2 dB on the 2mix test set. On the 5mix test set, the gap narrows to about 0.1 dB. This suggests that, under heavy overlap, including a full set of negative labels at every iteration does not necessarily yield linear or proportional gains. A more structured use of negative constraints can achieve comparable suppression at lower computational cost.

We attribute this trend to two main factors. First, \textit{text-chain} does not use negative text at the beginning of the chain. This lack of negative constraints has a larger impact under low-overlap conditions, especially for 2mix. As the number of sources increases, the early iterations account for a smaller fraction of the overall outputs, and their adverse effect is diluted. Second, when the mixture becomes more crowded, adding more negative labels exhibits diminishing returns. This is particularly true when events are semantically related or frequently co-occur. In contrast, \textit{text-chain} applies negative constraints only to events that have already been separated. This design aligns well with our default easy-to-hard schedule. Early, easier events need less negative supervision. Later iterations focus on harder events that are more susceptible to interference. These events naturally benefit from a larger set of accumulated negative labels. As a result, stronger negative constraints are effectively allocated to the tail of the chain.

\begin{table}[htb!]
\centering
\caption{SI-SDRi comparison of different separation orders on VGGSound under two SNR test sets.}
\label{tab:snr_order}
%\resizebox{0.95\columnwidth}{!}{
\begin{tabular}{llcccc}
\toprule
\textbf{SNR Range} & \textbf{Order} &
\textbf{2mix} & \textbf{3mix} &
\textbf{4mix} & \textbf{5mix} \\
\cmidrule(r){1-1} \cmidrule(r){2-2} \cmidrule(r){3-6}
\multirow{3}{*}{SNR $\sim$ [-3, 3] dB}
& easy-to-hard & \textbf{8.137} & \textbf{6.588} & \textbf{5.615} & \textbf{5.129} \\
& random & 8.113 & 6.544 & 5.544 & 5.047 \\
& hard-to-easy & 8.074 & 6.464 & 5.478 & 4.979 \\
\midrule
\multirow{3}{*}{SNR $\sim$ [-10, 10] dB}
& easy-to-hard & \textbf{6.540} & \textbf{5.503} & \textbf{4.600} & \textbf{3.918} \\
& random & 6.449 & 5.435 & 4.545 & 3.862 \\
& hard-to-easy & 6.426 & 5.314 & 4.386 & 3.776 \\
\bottomrule
\end{tabular}
%}
\end{table}

Finally, the full ChainSep consistently outperforms the text-only variants across all mixture levels. This further indicates that the chained iterative process and the acoustic context propagation enabled by the audio pool provide two complementary sources of improvement.

\subsubsection{Effect of Separation Order}

ChainSep uses event confidence scores predicted by an upstream AED model to determine the separation order. In the default setting, we follow a high-to-low (easy-to-hard) confidence schedule: the model separates relatively easy, more salient events first, and then moves on to lower-confidence events. To examine the importance of the order, we compare this default order with a random order and a reversed hard-to-easy order. Table~\ref{tab:snr_order} reports the results of the same model with different ordering strategies.

We first evaluate on the test set that matches the training setup, where inter-source SNR is sampled from $[-3, 3]$ dB. Under this condition, the default order achieves slightly higher SI-SDRi than both random and hard-to-easy orders across 2$\sim$5 source mixtures. The gains are modest, suggesting that when source energies are relatively balanced, the ordering strategy is helpful but not dominant.

In real-world scenes, energy gaps between events are often larger. We therefore construct a more challenging test set by expanding the SNR sampling range from $[-3, 3]$ dB to $[-10, 10]$ dB. As shown in Table~\ref{tab:snr_order}, the benefit of the AED order becomes more pronounced in this setting. The default order consistently outperforms both random and hard-to-easy orders, with clearer gains under heavy overlap (4mix and 5mix). Intuitively, when a mixture contains high-SNR salient events and low-SNR difficult events, separating high-confidence events first allows the audio pool to accumulate higher-quality acoustic priors, which in turn help estimate later low-SNR targets. Reversing the chain has the opposite effect: it tends to inject lower-quality estimates early, which weakens subsequent iterations.

In summary, this experiment suggests that the AED-based easy-to-hard order is a useful scheduling heuristic, especially when mixtures contain larger energy imbalance. However, the gains over random ordering are moderate, indicating that AED confidence should be viewed as a practical proxy rather than a perfect measure of separation difficulty.

\begin{table}[htb!]
\centering
\caption{SI-SDRi results on the VGGSound unseen-class test set.}
\label{tab:vggsound_unseen_2to5mix}
% \resizebox{1.0\columnwidth}{!}{
\begin{tabular}{lcccc}
\toprule
\textbf{Model} &
\textbf{2mix} &
\textbf{3mix} &
\textbf{4mix} &
\textbf{5mix} \\
\cmidrule(r){1-1} \cmidrule(r){2-2} \cmidrule(r){3-3} \cmidrule(r){4-4} \cmidrule(r){5-5}
AudioSep & 0.978 & 1.075 & 1.115 & 1.017 \\
CLAPSep  & 5.560 & 4.199 & 3.277 & 2.759 \\
ChainSep & \textbf{6.206} & \textbf{4.946} & \textbf{4.134} & \textbf{3.280} \\
\bottomrule
\end{tabular}
% }
\end{table}

\begin{table*}[htb!]
\centering
\caption{Separation results of ChainSep on VGGSound-AS-Test using ground-truth (GT) label queries versus AED Top-K label queries.}
\label{tab:gt_vs_aed_topk}
% \resizebox{1.0\columnwidth}{!}{
\begin{tabular}{lcccccccc}
\toprule
\multirow{2}{*}{\textbf{Query Type}} &
\multicolumn{2}{c}{\textbf{2mix}} &
\multicolumn{2}{c}{\textbf{3mix}} &
\multicolumn{2}{c}{\textbf{4mix}} &
\multicolumn{2}{c}{\textbf{5mix}} \\
& SDRi & SI-SDRi & SDRi & SI-SDRi & SDRi & SI-SDRi & SDRi & SI-SDRi \\
\cmidrule(r){1-1} \cmidrule(r){2-3} \cmidrule(r){4-5} \cmidrule(r){6-7} \cmidrule(r){8-9}
GT labels & 9.187 & 8.137 & 7.895 & 6.588 & 6.922 & 5.615 & 6.399 & 5.129 \\
AED Top-K labels & 8.182 & 7.018 & 6.193 & 4.876 & 5.597 & 4.312 & 5.217 & 4.009 \\
\bottomrule
\end{tabular}
% }
\end{table*}

\subsubsection{Generalization to Unseen Classes}

To assess generalization under an open-set setting, we additionally select 15 event classes from VGGSound that do not appear in the training set. We construct 2$\sim$5 source mixture test sets using these unseen classes and evaluate the models. As shown in Table~\ref{tab:vggsound_unseen_2to5mix}, all methods experience a drop in SI-SDRi on unseen classes compared with seen classes. This is expected in open-set evaluation. However, across all 2$\sim$5 source mixture conditions, ChainSep consistently achieves the highest SI-SDRi. Compared with CLAPSep, it improves SI-SDRi by about 0.5-0.8 dB on average. Compared with AudioSep, it is roughly 2-5 dB higher in most cases.

Together with our analysis of seen-class experiments, these results suggest that chained iterative separation and the audio-pool mechanism do more than memorize training classes. They leverage acoustic context within the mixture itself and maintain strong separation capability even for unseen target categories. This leads to better generalization in universal, open-set sound separation.

\subsection{Experiments of Query-free Separation}

In all the previous experiments, it is assumed that the audio events in the mixed signal are known in prior. In practical applications, however, the set of events present in a mixture is often unknown beforehand. Therefore, the query-based separation is not applicable. However, we can first use an AED model to detect audio events, and then perform separation using these event labels. In other words, using the query-based approach to perform query-free separation. 
This clearly introduces additional errors caused by the AED model, but performance with this configuration will reveal the model's practical value across a broader application scope.  

\subsubsection{Results with Top K}

In this experiment, we first run an AED model on the mixture to recognize audio events, and then select the top-K predicted labels by confidence and use them as text queries. ChainSep performs chained separation based on these queries. Here, we set K to match the true number of sources in the mixture. This allows us to remove the estimation error of K. We conduct experiments on the VGGSound test set. The results are reported in Table~\ref{tab:gt_vs_aed_topk}.

Compared with GT-label querying, the AED Top-K mode shows a clear performance drop in both SDRi and SI-SDRi. The gap is about 1.0-1.7 dB. Even so, the AED Top-K mode still achieves around 4-7 dB SI-SDRi for 2$\sim$5 source mixtures, which indicates an overall separation quality that remains acceptable.

This gap mainly reflects the current recognition ceiling of AED models over large class vocabularies. When the label space is large, existing AED systems typically have limited accuracy. In multi-source mixtures, missed detections and false positives are therefore hard to avoid, and they directly cap the performance of downstream chained separation. In many practical applications, however, users often focus on a limited set of event categories within a specific domain. Under such a constrained label set, AED accuracy is usually much higher. We therefore expect that, in application-oriented deployments, the query-free Top-K separation mode will better realize the benefits of our framework.

\subsubsection{Results with Thresholding}

\begin{table}[htb!]
\centering
\caption{Per-class AED threshold selection on the 2$\sim$5mix validation set using $F_1$ and $F_{0.5}$. Max \#Act. is the maximum number of activated events observed on the validation set.}
\label{tab:4-6-threshold}
\setlength{\tabcolsep}{3.5pt} % default ~6pt
\renewcommand{\arraystretch}{1.05} % default 1.0; try 0.95--1.05
\begin{tabular}{@{}lccccccc@{}}
\toprule
\multirow{2}{*}{\textbf{Criterion}} &
\multicolumn{2}{c}{\textbf{F-score}} &
\multicolumn{2}{c}{\textbf{Precision}} &
\multicolumn{2}{c}{\textbf{Recall}} &
\multirow{2}{*}{\textbf{Max \#Act.}} \\
\cmidrule(lr){2-3}\cmidrule(lr){4-5}\cmidrule(lr){6-7}
& \textbf{Mean} & \textbf{Median} & \textbf{Mean} & \textbf{Median} & \textbf{Mean} & \textbf{Median} & \\
\midrule
$F_1$     & 0.468 & 0.483 & 0.483 & 0.488 & 0.488 & 0.494 & 12 \\
$F_{0.5}$ & 0.513 & 0.511 & 0.594 & 0.617 & 0.367 & 0.364 & 8 \\
\bottomrule
\end{tabular}
\end{table}

\begin{table}[htb!]
\centering
\caption{Query-free separation with unknown event cardinality on VGGSound-AS-Test (2$\sim$5mix) using $F_{0.5}$-selected per-class thresholds. SDRi/SI-SDRi are reported on the $\hat{K}=K$ subset. Over-/under-estimated count statistics are also shown.}
\label{tab:4-6-unknownK}
% \resizebox{1.0\columnwidth}{!}{
\begin{tabular}{lccccc}
\toprule
\multirow{2}{*}{\textbf{Test Set}} &
\multicolumn{3}{c}{\textbf{Count Matched ($\hat{K}=K$)}} &
\multicolumn{2}{c}{\textbf{Count Mismatched}} \\
\cmidrule(lr){2-4}\cmidrule(lr){5-6}
& \textbf{SDRi} & \textbf{SI-SDRi} & \textbf{\#Mixtures} & \textbf{Over} & \textbf{Under} \\
\midrule
VGG-2mix & 8.389 & 7.196 & 408 (20\%) & 1528 & 64 \\
VGG-3mix & 6.964 & 5.631 & 679 (34\%) & 871  & 450 \\
VGG-4mix & 6.447 & 5.209 & 512 (26\%) & 334  & 1154 \\
VGG-5mix & 5.758 & 4.528 & 181 (9\%)  & 78   & 1741 \\
\bottomrule
\end{tabular}
% }
\end{table}

In the previous subsection, we assumed that the event labels are unknown, but that the number of events $K$ in the mixture is known. We can therefore directly use the AED Top-K predicted labels as queries to drive ChainSep. 

In this experiment, we try an even more realistic and more challenging setting, where both the event labels and the event count are unknown. In this case, the system must first use AED to select a set of events based on confidence thresholds, and then use this predicted set to perform separation. Our experiments evaluate two aspects: (1) the reliability of AED in event activation and counting, and (2) the achievable separation performance when the separation model is conditioned on the predicted label set.

We first need to determine an activation threshold for each AED event class. We construct a validation set with 2$\sim$5mix mixtures using the same generation strategy as the test set. We then search for the optimal threshold for each class on this validation set. We compare two threshold-selection criteria. The first is based on the $F_1$ score, which equally weights precision and recall. The second is based on the $F_{0.5}$ score, which favors precision. We choose $F_{0.5}$ because chained separation is more sensitive to false positives. When an AED over-predicts, it introduces additional queries and extra chain steps, which can increase the risk of error accumulation. In contrast, moderate missed detections usually result only in missing some target events and do not necessarily compromise the separation of the remaining events.

As shown in Table~\ref{tab:4-6-threshold}, using $F_{0.5}$ substantially improves precision compared with $F_1$. It also reduces the maximum number of predicted events across classes from 12 to 8, which aligns with our goal of controlling over-prediction. Although recall decreases accordingly, $F_{0.5}$ achieves higher mean and median F-scores overall. We therefore use the class-wise thresholds selected by $F_{0.5}$ for all separation experiments in this section.

For separation evaluation, the unknown-count setting introduces a key challenge. When the AED-activated event count $\hat{K}$ differs from the true event count $K$, conventional permutation invariant training (PIT) \cite{yu2017permutation}-based SDR/SI-SDR computation is no longer directly comparable. This issue is most severe when $\hat{K}>K$. If the extra outputs are matched with silence, the resulting scores can become extremely negative and dominate the mean, making the overall average SDR/SI-SDR difficult to interpret. For this reason, we decompose the results into two parts: counting quality and separation quality. (i) We report the proportions of samples where $\hat{K}=K$, $\hat{K}>K$ and $\hat{K}<K$, which measure the counting reliability of AED in the end-to-end pipeline. (ii) We compute SDRi and SI-SDRi using PIT only on the subset of samples with $\hat{K}=K$. This reflects the achievable performance of the separator when the count is correct, and can be viewed as a conditional upper bound for separation quality under this realistic pipeline. This reporting strategy avoids metric distortion and makes it easier to identify the bottleneck. It clarifies how separator capacity and AED counting reliability each constrain overall usability.

Table~\ref{tab:4-6-unknownK} reports the results using the $F_{0.5}$ thresholds. On the subset where $\hat{K}=K$, we obtain strong SDRi/SI-SDRi across all 2$\sim$5mix settings. This shows that, as long as the upstream AED estimates the event count correctly, ChainSep can reliably execute chained separation and effectively suppress cross-event interference.

The proportion of samples with $\hat{K}=K$ varies non-monotonically across mixture levels. It is highest for 3mix, followed by 4mix and 2mix, and it is lowest for 5mix. We attribute this pattern to how thresholds are selected. The class-wise activation thresholds are jointly optimized on a validation set that mixes 2$\sim$5mix conditions. This objective targets average performance over that mixture distribution. As a result, counting accuracy can peak around the mid-overlap region of the validation distribution (e.g., 3mix/4mix), rather than changing monotonically with the number of sources. This does not imply that AED has an inherent advantage at any fixed mixture level. Instead, it reflects an implicit distributional fit induced by using a single set of thresholds. In practice, thresholds can be calibrated to the target deployment distribution or replaced with adaptive strategies to improve counting robustness.

Looking at error types provides additional insight. For 2mix, the lower $\hat{K}=K$ rate is mainly driven by over-prediction. For 4$\sim$5mix, errors gradually shift toward under-prediction. This is consistent with increasing mixture difficulty and with the $F_{0.5}$ criterion. Under low overlap, mild noise or co-occurring events can more easily trigger spurious activations, leading to false positives. Under heavy overlap, weak events are more likely to be overlooked, and a precision-oriented threshold further reduces their activation probability, increasing the missed-detection rate.

Overall, the results in this section provide a closer look at performance in realistic scenarios. They show that ChainSep achieves stable separation quality when the event count is correct, but under heavy overlap, it remains strongly constrained by the upstream AED’s counting reliability. Future work can explore more robust end-to-end evaluation protocols, as well as counting or thresholding strategies that better align with chained separation, to improve overall usability in a real deployment pipeline.

\subsection{Inference Cost Analysis}

To assess the computational overhead introduced by chained inference, we compare the runtime of ChainSep with CLAPSep on VGGSound-AS-Test.

\begin{table}[htb!]
\centering
\caption{RTF comparison on VGGSound-AS-Test.}
\label{tab:runtime}
\begin{tabular}{lcccc}
\toprule
\textbf{Model} & \textbf{2mix} & \textbf{3mix} & \textbf{4mix} & \textbf{5mix} \\
\midrule
CLAPSep  & 0.0050 & 0.0056 & 0.0058 & 0.0059 \\
ChainSep & 0.0114 & 0.0158 & 0.0214 & 0.0261 \\
\bottomrule
\end{tabular}
\end{table}

As shown in Table~\ref{tab:runtime}, ChainSep incurs higher inference cost than CLAPSep because multiple separation steps are executed sequentially. The RTF increases with the number of sources, from 0.0114 for 2mix to 0.0261 for 5mix, corresponding to 2.29$\times$ -- 4.42$\times$ the cost of CLAPSep. Nevertheless, all RTF values remain far below 1.0, indicating that ChainSep still runs faster than real time under the measured setup. Thus, ChainSep is more suitable for offline or semi-online applications where robustness is prioritized, while single-pass methods may be preferable for strict real-time use or when only one known target needs to be extracted.

\section{Conclusion}

We propose ChainSep, a chained iterative framework for label-derived text-queried sound separation. ChainSep combines an AED-guided easy-to-hard schedule with an audio-pool module to explicitly model acoustic context within the mixture and propagate it across iterations. This extends conventional independent querying to a chained separation process with audio-text bimodal querying, enabling more effective suppression of cross-event interference and improved robustness under complex mixtures.

Experimental results show that ChainSep consistently outperforms mainstream baselines across a range of mixture settings on AudioSet and VGGSound, while maintaining strong open-set generalization to unseen classes. Ablation studies further confirm the effectiveness and complementarity of the chained iteration mechanism and the audio-pool module. Under automated settings without human-provided queries, ChainSep also demonstrates robust separation capability. At the same time, the results highlight a key challenge: in more realistic, complex scenarios, end-to-end performance remains constrained by the reliability of upstream event detection.

In future work, we will improve the efficiency of chained inference and explore joint designs with stronger AED models and more robust end-to-end evaluation protocols. These efforts will reduce reliance on predefined source counts and threshold calibration, and further validate the framework across more realistic and challenging acoustic scenes. In addition, we will investigate the integration of ChainSep with generative separation frameworks, such as diffusion- and flow-based models, to further improve the perceptual quality of separated audio under heavily overlapped conditions.

%\section*{Acknowledgments}
%This should be a simple paragraph before the References to thank those %individuals and institutions who have supported your work on this article.

%{\appendix[Proof of the Zonklar Equations]
%Use $\backslash${\tt{appendix}} if you have a single appendix:
%Do not use $\backslash${\tt{section}} anymore after $\backslash${\tt{appendix}}, only $\backslash${\tt{section*}}.
%If you have multiple appendixes use $\backslash${\tt{appendices}} then use $\backslash${\tt{section}} to start each appendix.
%You must declare a $\backslash${\tt{section}} before using any $\backslash${\tt{subsection}} or using $\backslash${\tt{label}} ($\backslash${\tt{appendices}} by itself
% starts a section numbered zero.)}

%{\appendices
%\section*{Proof of the First Zonklar Equation}
%Appendix one text goes here.
% You can choose not to have a title for an appendix if you want by leaving the argument blank
%\section*{Proof of the Second Zonklar Equation}
%Appendix two text goes here.}

\bibliographystyle{IEEEtran}
\bibliography{ref}

\newpage

%\section{Biography Section}
%If you have an EPS/PDF photo (graphicx package needed), extra braces are
% needed around the contents of the optional argument to biography to prevent
% the LaTeX parser from getting confused when it sees the complicated
% $\backslash${\tt{includegraphics}} command within an optional argument. (You can create
% your own custom macro containing the $\backslash${\tt{includegraphics}} command to make things
% simpler here.)
 
%\vspace{11pt}

%\bf{If you include a photo:}\vspace{-33pt}
%\begin{IEEEbiography}[{\includegraphics[width=1in,height=1.25in,clip,keepaspectratio]{fig1}}]{Michael Shell}
%Use $\backslash${\tt{begin\{IEEEbiography\}}} and then for the 1st argument %use $\backslash${\tt{includegraphics}} to declare and link the author photo.
%Use the author name as the 3rd argument followed by the biography text.
%\end{IEEEbiography}

%\vspace{11pt}

%\bf{If you will not include a photo:}\vspace{-33pt}
%\begin{IEEEbiographynophoto}{John Doe}
%Use $\backslash${\tt{begin\{IEEEbiographynophoto\}}} and the author name as the argument followed by the biography text.
%\end{IEEEbiographynophoto}

\vfill

\end{document}